\documentclass[letterpaper,journal]{IEEEtran}
\usepackage{amsthm,amsmath,amssymb}
\usepackage{mathrsfs}
\usepackage{array}
\usepackage[caption=false,font=normalsize,labelfont=sf,textfont=sf]{subfig}
\usepackage{textcomp}
\usepackage{stfloats}
\usepackage{url}
\usepackage{verbatim}
\usepackage{graphicx}
\usepackage{cite}
\usepackage{color}  
\usepackage{bm}
\usepackage{mathtools}
\usepackage{multirow}
\usepackage[ruled,vlined,linesnumbered]{algorithm2e}
\usepackage{afterpage}
\usepackage{eurosym}
\usepackage[hidelinks]{hyperref}
\usepackage{cases}
\usepackage{nomencl}
\usepackage{etoolbox}

\begin{document}

\title{Optimal Energy Management for EV-Edge Collaborative LLM Fine-Tuning}

\author{Jiazhen Cheng, Weifeng Zhong, Shengli Xie, \IEEEmembership{Fellow, IEEE,} and Dong In Kim, \IEEEmembership{Life Fellow, IEEE}
	\thanks{Jiazhen Cheng, Weifeng Zhong, and Shengli Xie are with the School of Automation, Guangdong University of Technology, Guangzhou 510006, China (e-mail: cjz902002@qq.com; wfzhongs@gdut.edu.cn; shlxie@gdut.edu.cn).}
\thanks{Dong In Kim is with the Department of Electrical and Computer Engineering, Sungkyunkwan University, Suwon 16419, South Korea (e-mail: dongin@skku.edu).}
}

\maketitle

\begin{abstract}
	Advanced electric vehicles (EVs) are becoming intelligent mobile terminals that rely on large language models (LLMs) to support intelligent driving assistance, in-vehicle entertainment, and human--vehicle interaction.
	To deliver personalized services, EV-side LLMs need to be fine-tuned with vehicle- and user-specific data.
	Different from other mobile devices, EVs serve as both flexible energy storage units and edge computing nodes, which can offer both energy and computing support to their own LLM fine-tuning workload when they are parked.
	This letter proposes a multi-time-slot energy-computing co-optimization model for EV-edge collaborative LLM fine-tuning in a charging station integrated with edge servers.
	The model coordinates EV charging/discharging and grid power purchase while partitioning the LLM training workload between parked EVs and edge servers and allocating edge resources.
	We formulate an energy cost minimization problem under constraints of EV battery dynamics and split learning, resulting in a mixed-integer nonlinear programming (MINLP) problem.
	To solve the problem efficiently, an alternating optimization (AO) algorithm is developed to decompose the MINLP problem into two tractable subproblems.
	Simulation results show that the proposed model achieves cost-effective LLM fine-tuning by fully exploiting EVs' charging/discharging flexibility and idle onboard computing resources.
\end{abstract}


\section{Introduction}

Recent advances in vehicular intelligence are reshaping electric vehicles (EVs) from transportation tools into interactive and service-oriented mobile platforms. 
With the support of large language models (LLMs), EVs can provide more natural and context-aware functions, such as driving assistance, in-vehicle infotainment, and human--vehicle interaction~\cite{liu2024resource}. 
To better adapt these services to individual drivers, vehicle operating states, and driving scenarios, onboard LLMs need to be fine-tuned with vehicle- and user-specific data. 
Compared with conventional mobile terminals, parked EVs can not only leverage their batteries to provide local energy flexibility, where coordinated charging/discharging helps shift energy demand from high price to low price periods, but also utilize idle onboard processors to execute part of the LLM fine-tuning workload, thereby alleviating the computational burden on edge servers~\cite{EV2ds}. 
Therefore, charging stations integrated with edge servers provide a promising platform to jointly coordinate EV battery flexibility and onboard computing resources for cost-effective LLM fine-tuning~\cite{rong_2024}.

Existing studies have investigated LLM deployment and optimization in edge and vehicular systems from different perspectives, including LLM inference offloading~\cite{liu2024resource}, collaborative edge fine-tuning~\cite{liuchang2026}, energy-efficient split learning~\cite{li2025energy}, and resource-efficient personal LLM fine-tuning~\cite{ye2026resource}.
These studies mainly focus on communication and computation tradeoffs, split layer selection, server side resource allocation, or device collaboration.
However, they do not focus on EVs and thus lack consideration of both EV specific energy flexibility and onboard computing capability as active resources for LLM fine-tuning. 
Parked EVs' batteries provide flexible energy to support LLM fine-tuning on edge servers and reduce grid dependence during high price periods, while their idle onboard processors can execute part of the fine-tuning workload. 
Meanwhile, training workload allocation affects charging station energy consumption and further reshapes EV charging/discharging schedules. 
Therefore, EV energy management and LLM training scheduling are coupled under dynamic EV availability and time-varying electricity prices. 
Coordinating these two resources can shift energy demand to low price periods and reduce energy cost.

In this letter, we investigate the energy cost minimization of EV-edge collaborative LLM fine-tuning.
We consider a charging and computing station (CCS), which is a charging station integrated with edge servers to satisfy EV charging and onboard LLM fine-tuning demands.
In the CCS, parked EVs provide both battery flexibility and onboard computing capability, while edge servers collaborate with EVs to complete the LLM fine-tuning workload under the split learning framework.
The main contributions of this letter are summarized as follows.
First, we propose an EV-edge collaborative LLM fine-tuning model and formulate a joint energy-computing co-optimization problem to minimize the total energy cost of the CCS. 
The problem incorporates decisions on EV charging/discharging, grid power purchase, split layer selection, and training step allocation.
Second, we develop an alternating optimization (AO) algorithm to solve the resulting mixed-integer nonlinear cost minimization problem.
Third, simulation results demonstrate that the proposed model achieves a lower total energy cost than two ablated models by effectively leveraging EV energy flexibility and onboard computing resources in EV-edge collaborative LLM fine-tuning.


%

	\section{System Model and Problem Formulation}
	\begin{figure}[t]
		\centering
		\includegraphics[width=\linewidth]{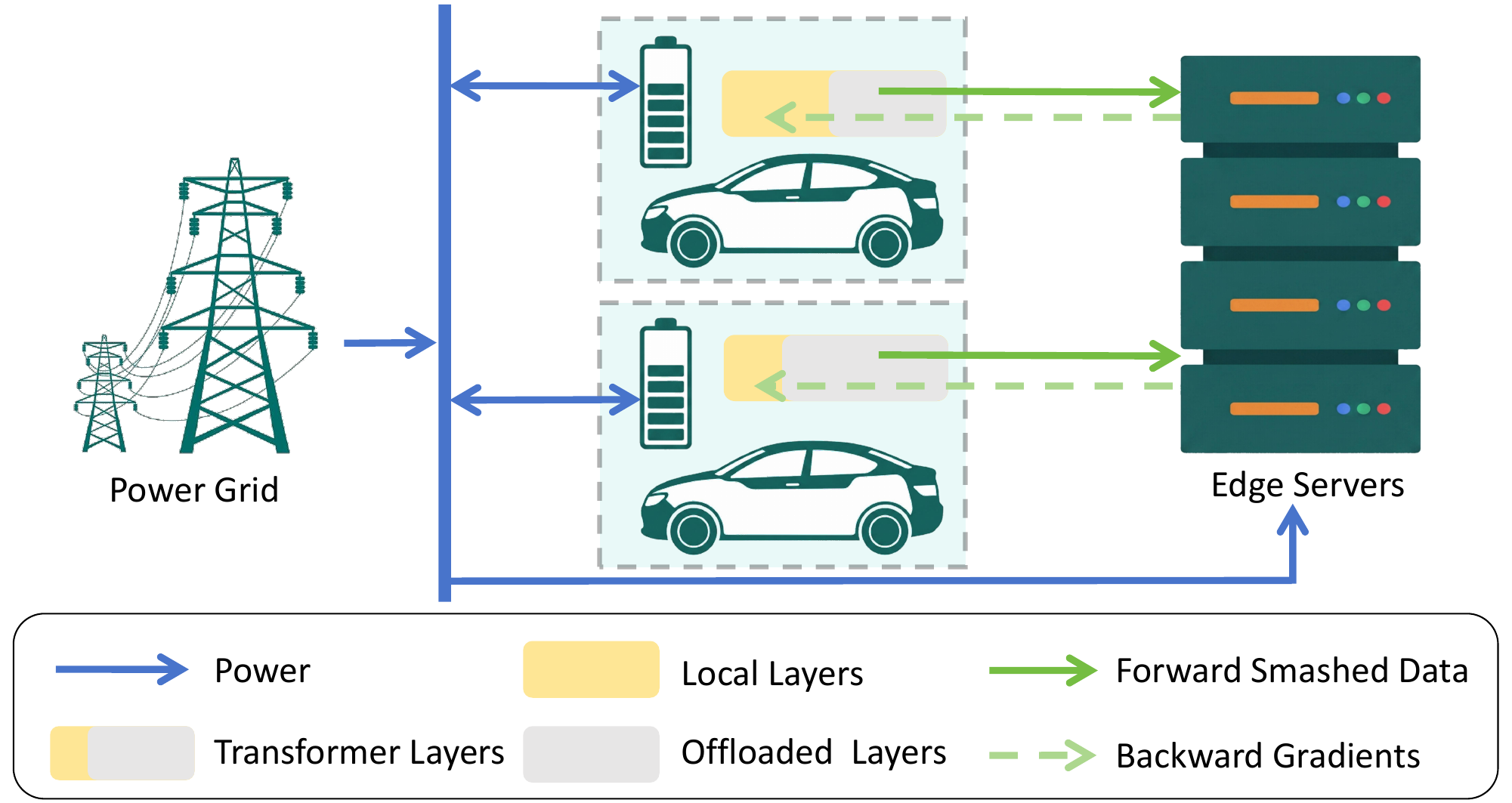}
		\caption{The proposed CCS satisfying the charging and LLM fine-tuning demands of parked EVs.}
		\label{fig:system_model}
	\end{figure}

As illustrated in Fig.~\ref{fig:system_model}, we consider a CCS equipped with bidirectional chargers and a cluster of homogeneous edge servers to satisfy both EV charging and LLM fine-tuning demands.
This letter assumes that the edge servers are used exclusively for LLM fine-tuning, although the proposed model can be extended to other edge computing tasks.
This work focuses on day-ahead scheduling and assumes that the required information on the system over the upcoming operating day is available.
Ahead of the operating day, each EV $i \in \mathcal{I}$ reserves a CCS parking space and reports its arrival and departure times, charging requirement, and training requirement. 
Day-ahead electricity prices are obtained through forecasting \cite{day_ahead_message}.
The operational horizon is divided into $T$ time slots, each with a duration of $\Delta t$, indexed by $t \in \mathcal{T} = \{1, 2, \dots, T\}$.

\subsection{EV Battery Model}
Let $p_{i,t}^{\text{c}}$ and $p_{i,t}^{\text{d}}$ denote the charging and discharging power of EV $i$ in time slot $t$, respectively.
We have
\begin{subequations}
	\label{eq_energy_bounds}
	\begin{align}
		0 \le p_{i,t}^\text{c} \le B_{i,t} P_i^\text{c,max}, \quad \forall i \in \mathcal{I}, t \in \mathcal{T}, \label{eq_charge_bound} \\
		0 \le p_{i,t}^\text{d} \le B_{i,t} P_i^\text{d,max}, \quad \forall i \in \mathcal{I}, t \in \mathcal{T}, \label{eq_discharge_bound}
	\end{align}
\end{subequations}
where the binary indicator $B_{i,t}$ equals $1$ if EV $i$ is parked at the CCS during time slot $t$, and equals $0$ otherwise. 
The parameters $P_i^\text{c,max}$ and $P_i^\text{d,max}$ denote the maximum charging and discharging power of EV $i$, respectively.
The EV battery energy state $e_{i,t}$ satisfies
\begin{subequations}
	\label{eq_battery_dynamics}
	\begin{align}
		e_{i,t} &= e_{i,t-1} + \left( \eta^\text{c}_{i} p_{i,t}^\text{c} - \frac{p_{i,t}^\text{d}}{\eta^\text{d}_{i}} \right) \Delta t - e^\text{cmp}_{i,t}, \;\nonumber \\
		&\quad \forall i \in \mathcal{I}, t \in \mathcal{T}, \label{eq_soc_evolution} \\ 
		E_i^\text{min} &\le e_{i,t} \le E_i^\text{max}, \quad \forall i \in \mathcal{I}, t \in \mathcal{T}, \label{eq_soc_limits} \\
		e_{i,t_i^\text{out}} &\ge E_i^\text{req}, \quad \forall i \in \mathcal{I}, \label{eq_soc_departure}
	\end{align}
\end{subequations}
where $\eta^\text{c}_{i}$ and $\eta^\text{d}_{i}$ are the charging and discharging efficiencies.
The variable $e^\text{cmp}_{i,t}$ denotes the EV computing energy consumption, which will be detailed later.
The parameters $E_i^\text{min}$ and $E_i^\text{max}$ define the battery capacity bounds; $t_i^\text{out}$ denotes the departure time; and $E_i^\text{req}$ is the required energy upon departure.

\subsection{Split Learning Model}
Given the limited computational capacity of EVs and the need to protect their raw data, we adopt the split learning paradigm.
An $L$-layer transformer is divided into a local part and an offloaded part.
Let $a_{i,t} \in \mathbb{Z}$ denote the number of transformer layers processed by EV $i$ in time slot $t$, which is constrained by
\begin{subequations}
	\label{eq_cut_layer_range}
	\begin{align}
		x_{i,t} \le a_{i,t} \le  x_{i,t} (L-1), 
		\quad a_{i,t}\in\mathbb{Z}, 
		\quad \forall i \in \mathcal{I}, t \in \mathcal{T}, \label{eq_active_split_layer}\\
		x_{i,t} \in \{0,1\}, \quad x_{i,t} \le B_{i,t},
		\quad \forall i \in \mathcal{I}, t \in \mathcal{T}, \label{eq_training_activation}
	\end{align}
\end{subequations}
where $x_{i,t}$ is the training activation indicator. 
Specifically, $x_{i,t}=1$ indicates that EV $i$ is scheduled for LLM training in time slot $t$, whereas $x_{i,t}=0$ indicates that EV $i$ does not train its LLM in time slot $t$.

Based on the floating-point operations (FLOPs) estimation method in \cite{96FLOPS}, the per step fine-tuning workload is characterized by the transformer hyperparameters, including hidden state dimension $H$, vocabulary size $V$, batch size $B$, and text sequence length $S$.
Considering both forward and backward computations, FLOPs of a transformer layer $\psi^\text{tf}$ and the logit layer $\psi^\text{lg}$ for loss computation are given by
\begin{subequations}
	\label{72flops}
	\begin{align}
	\psi^\text{tf} &= 72 B S H^2 \left(1 + \frac{S}{6H}\right),\\
	\psi^\text{lg} &= 6 B S H V.
	\end{align}
\end{subequations}
The fine-tuning workloads executed by EV $i$ and offloaded to edge servers in time slot $t$ are respectively given by
\begin{subequations}
	\label{eq_workload}
	\begin{align}
		\psi_{i,t} &= a_{i,t}\psi^\text{tf}, \quad \forall i \in \mathcal{I}, t \in \mathcal{T}, \label{eq_workload_local} \\
		\psi_{i,t}^\text{s} &= x_{i,t}[(L-a_{i,t})\psi^\text{tf} + \psi^\text{lg}], \quad \forall i \in \mathcal{I}, t \in \mathcal{T}. \label{eq_workload_edge}
	\end{align}
\end{subequations}

The edge graphics processing unit (GPU) frequency $f_{i,t}^\text{s}$ allocated to EV $i$ is bounded by $x_{i,t}$ and the number of active servers $n_t^\text{on} \in \{0, 1, \dots, N\}$, formulated as
\begin{subequations}
	\label{eq_edge_resource_constraints}
	\begin{align}
		0 \le f_{i,t}^\text{s} &\le x_{i,t} F^{\text{s,max}}, 
		\quad \forall i \in \mathcal{I}, t \in \mathcal{T}, \label{eq_freq_individual} \\
		\sum_{i \in \mathcal{I}} f_{i,t}^\text{s} &\le n_t^\text{on} F^{\text{s,max}}, 
		\quad \forall t \in \mathcal{T}, \label{eq_freq_total} 
	\end{align}
\end{subequations}
where $F^{\text{s,max}}$ is the maximum frequency of a single active edge server. 
EV $i$'s GPU operates at its peak frequency $F_i^\text{max}$. 
Let $\{C_i, D_i\}$ and $\{C^\text{s}, D^\text{s}\}$ denote the core counts and FLOPs per cycle per core for EV $i$ and an edge server, respectively. 
The local and edge computation latencies~\cite{liuchang2026} are given by 
\begin{subequations}
	\label{eq_comp_latency}
	\begin{align}
		T_{i,t} &= \frac{\psi_{i,t}}{F_i^\text{max} C_i D_i}, \quad \forall i \in \mathcal{I}, t \in \mathcal{T}, \label{eq_latency_local} \\
		T_{i,t}^\text{s} &= \frac{\psi_{i,t}^\text{s}}{f_{i,t}^\text{s} C^\text{s} D^\text{s}}, \quad \forall i \in \mathcal{I}, t \in \mathcal{T}. \label{eq_latency_edge}
	\end{align}
\end{subequations}

Because the forward smashed data and backward gradients share identical tensor dimensions, the total two way transmission data volume per training step~\cite{Dtm} is formulated as
\begin{equation}
	\label{eq_data_volume}
	D^\text{tx} = 2 B S H Q,
\end{equation}
where $Q$ is the quantization bit width. 
Assuming symmetric uplink and downlink channel conditions under orthogonal frequency division multiple access, the achievable transmission rate $R_i^\text{s}$ between EV $i$ and the edge servers is formulated as
\begin{equation}
	\label{eq_trans_rate}
	R_i^\text{s} = B_i^\text{s} \log_2 \left( 1 + \frac{G_i^\text{s} P^\text{tx}_i}{\sigma^2 B_i^\text{s}} \right), \quad \forall i \in \mathcal{I},
\end{equation}
where $B_i^\text{s}$, $G_i^\text{s}$, $P^\text{tx}_i$, and $\sigma^2$ denote the allocated bandwidth, channel gain, transmission power, and noise power spectral density, respectively. 
Consequently, the transmission delay for both the forward and backward passes is derived as
\begin{equation}
	\label{eq_trans_delay}
	T_i^\text{tx} = \frac{D^\text{tx}}{R_i^\text{s}}, \quad \forall i \in \mathcal{I}.
\end{equation}

EV $i$ reports its fine-tuning demand $K_i^\text{req}$.
Let $k_{i,t} \in \mathbb{N}$ denote the number of training steps scheduled for EV $i$ in time slot $t$. 
The corresponding temporal and workload constraints are given by
\begin{subequations}
	\label{train_step}
	\begin{align}
	\label{eq_latency}
	&k_{i,t} (T_{i,t} + T_i^\text{tx} + T_{i,t}^\text{s}) \le \Delta t, \quad \forall i \in \mathcal{I}, t \in \mathcal{T},\\
	&0 \le k_{i,t} \le K^\text{req}_i x_{i,t}, \quad \forall i \in \mathcal{I}, t \in \mathcal{T},\\
	&\sum_{t \in \mathcal{T}} k_{i,t} = K^\text{req}_i , \quad \forall i \in \mathcal{I}, 
	\end{align}
\end{subequations}
where $x_{i,t}$ forces $k_{i,t}$ to zero when EV $i$ is not scheduled for training, while $K_i^{\text{req}}$ denotes the total number of training steps required by EV $i$, which must be completed within the scheduling horizon $\mathcal{T}$.

\subsection{Power Balance}
Denote by $P_i$ and $p_t^{\text{s}}$ the computing power consumption of EV $i$ and the edge servers in time slot $t$, respectively. Based on~\cite{CPU}, they satisfy
\begin{subequations}
	\label{eq_power_model}
	\begin{align}
		P_i &= P_i^\text{ind} + \delta_i (F_i^\text{max})^3, \quad \forall i \in \mathcal{I}, \label{eq_power_ev} \\
		e^\text{cmp}_{i,t} &= k_{i,t} P_i T_{i,t}, \quad \forall i \in \mathcal{I}, t \in \mathcal{T}, \label{eq_energy_ev} \\
		p_t^\text{s} &= P^{\text{s,max}} \left[ \rho n_t^\text{on} + (1-\rho) G_t^\text{u} \right], \quad \forall t \in \mathcal{T}, \label{eq_power_ccs} \\
		G_t^\text{u} &= \frac{\sum_{i \in \mathcal{I}} k_{i,t} \psi_{i,t}^\text{s}}{ F^{\text{s,max}} C^\text{s} D^\text{s} \Delta t}, \quad \forall t \in \mathcal{T}, \label{eq_utilization}
	\end{align}
\end{subequations}
where $P_i^\text{ind}$ denotes the static power consumption of EV $i$, including the transmission power $P_i^\text{tx}$; $\delta_i$ is the architecture capacitance coefficient; $P^{\text{s,max}}$ is the peak power of an edge server; and $\rho$ denotes the static power ratio of edge servers.

The system power balance constraint is formulated as
\begin{equation}
	\label{eq_power_balance}
	p^\text{s}_{t} + \sum_{i \in \mathcal{I}} p_{i,t}^\text{c} - \sum_{i \in \mathcal{I}} p_{i,t}^\text{d} = p_{t}^\text{grid}, \quad \forall t \in \mathcal{T},
\end{equation}
where the grid power purchase $p_{t}^\text{grid} \ge 0$.

\subsection{Cost Minimization}
Let $\bm{X} \triangleq \{p_{i,t}^\text{c}, p_{i,t}^\text{d}, p_t^\text{grid}, n_t^\text{on}, f_{i,t}^\text{s}, k_{i,t}, a_{i,t}, x_{i,t}, \forall i \in \mathcal{I}, t \in \mathcal{T}\}$ collect all decision variables.
To minimize the total energy cost of the CCS, the optimization problem is formulated as
\begin{equation*}
	\mathcal{P}_1:\min_{\bm{X}}
	\sum_{t \in \mathcal{T}}
	G_t^{\text{price}}p_t^{\text{grid}}\Delta t,
	\quad
	\text{s.t. }(1)-(13),
\end{equation*}
where $G_t^{\text{price}}$ denotes the time-of-use (TOU) electricity price in time slot $t$.
The cost reduction achieved by $\mathcal{P}_1$ represents the system level coordination benefit, whose allocation among participating EVs for incentives is left for future work.

\section{Solution}
Problem $\mathcal{P}_1$ is challenging to solve due to the mixed-integer and nonlinear couplings among the energy and training decisions. 
The edge computation latency in \eqref{eq_latency_edge} contains the fractional term $1/f_{i,t}^{\text{s}}$, and the utilization related terms involve products between the number of training steps $k_{i,t}$ and the split dependent workload $\psi_{i,t}^{\text{s}}$, which further depends on $a_{i,t}$. 
Therefore, $\mathcal{P}_1$ is a mixed-integer nonlinear programming (MINLP) problem. 
To solve $\mathcal{P}_1$, we first reformulate the fractional latency
constraint and then develop an AO algorithm.
The algorithmic procedure is summarized in Algorithm~\ref{alg:WSAO}.


\begin{algorithm}[t]
	\small
	\caption{AO for $\mathcal{P}_1$}
	\label{alg:WSAO}
	\KwIn{ $a_{i,t}^{(0)} = B_{i,t}, \forall i, t$, and tolerance $\epsilon > 0$.}
	\KwOut{$\bm{X}^{\text{en}*}, \bm{X}^{\text{ser}*}, \bm{X}^{\text{tr}*}$}
	
	\textbf{Phase 1: Initialization} \\
	Given the initial workload allocation $a_{i,t}^{(0)}$\;
	Solve relaxed $\mathcal{P}_1$ (MIQCP) to obtain initial solution $\bm{X}^{\text{tr}(0)}$ and compute initial objective value $F^{(0)}$\;
	Initialize iteration index $n \leftarrow 1$\;
	
	\textbf{Phase 2: Alternating Optimization} \\
	\Repeat{$\frac{| F^{(n)} - F^{(n-1)} |}{| F^{(n-1)} |} \le \epsilon$}{

		\textit{Step 1: Resource Management (MILP)}: Fix workload variables $\bm{X}^{\text{tr}} \leftarrow \bm{X}^{\text{tr}(n-1)}$, solve $\mathcal{P}_{1\text{-A}}$ to yield energy decisions $\bm X^{\text{en}(n)}$ and edge server resource decisions $\bm{X}^{\text{ser}(n)}$;\\

		\textit{Step 2: Workload Scheduling (MIQCP)}: Fix edge server resource variables $\bm X^{\text{ser}} \leftarrow \bm X^{\text{ser}(n)}$,
		solve $\mathcal{P}_{1\text{-B}}$ to yield $\bm X^{\text{en}(n)}$ and $\bm X^{\text{tr}(n)}$\;

		Calculate current objective value $F^{(n)}$\;
		$n \leftarrow n + 1$\;
	}
	\Return {$\bm{X}^{\text{ {en}*}} = \bm{X}^{\text{en}(n)}, \bm{X}^{\text{ {ser}*}} = \bm{X}^{\text{ser}(n)}, \bm{X}^{\text{ {tr}*}} = \bm{X}^{\text{tr}(n)}$.}
\end{algorithm}

First, we aim to obtain an initial solution.
Constraint \eqref{eq_latency} is reformulated by multiplying both sides by $f_{i,t}^\text{s}$, and we have
\begin{equation}
	\label{eq_latency_reformulated}
	k_{i,t} f_{i,t}^\text{s} (T_{i,t} + T_i^\text{tx}) + k_{i,t} \frac{\psi_{i,t}^\text{s}}{C^\text{s} D^\text{s}} \le \Delta t f_{i,t}^\text{s}.
\end{equation}

By setting $a_{i,t}^{(0)} = B_{i,t}$, $\psi_{i,t}^\text{s}$ reduces to a constant, restricting the nonconvexity exclusively to the bilinear term $k_{i,t} f_{i,t}^\text{s}$. 
Consequently, $\mathcal{P}_1$ is relaxed into a tractable mixed-integer quadratically constrained programming (MIQCP) problem to yield an initial $k_{i,t}^{(0)}$.

For clarity, the decision variables are grouped into energy variables 
$\bm X^{\text{ en}}=\{p_{i,t}^{\text{c}}, p_{i,t}^{\text{ d}}, p_t^{\text{ grid}}, \forall i \in \mathcal{I}, t \in \mathcal{T}\}$, 
edge server resource variables 
$\bm X^{\text{ ser}}=\{n_t^{\text{ on}}, f_{i,t}^{\text{ s}}, \forall i \in \mathcal{I}, t \in \mathcal{T}\}$, 
and training scheduling variables 
$\bm X^{\text{ tr}}=\{k_{i,t}, a_{i,t}, x_{i,t}, \forall i \in \mathcal{I}, t \in \mathcal{T}\}$. 
Given an initial feasible solution $\bm X^{{\text{ tr}}(0)}$, the AO algorithm 
alternates between two subproblems until convergence. Specifically, the first 
subproblem fixes $\bm X^{\text{ tr}}$ and optimizes $\bm X^{\text{en}}$ and 
$\bm X^{\text{ ser}}$, while the second subproblem fixes $\bm X^{\text{ ser}}$ and 
jointly optimizes $\bm X^{\text{ en}}$ and $\bm X^{\text{ tr}}$.
The energy variables are re-optimized in both subproblems so that the charging/discharging and 
grid purchase decisions can be consistently adjusted with the updated training 
and edge server resource decisions, thereby improving the cost-minimization performance.


\subsubsection*{Subproblem 1: Resource Management}

In the \(n\)-th iteration, given \(\bm X^{\text{tr}(n-1)}\), the bilinear terms $k_{i,t}a_{i,t}$ become constants. 
Accordingly, \(\mathcal{P}_1\) becomes a MILP problem with respect to \(\bm X^{\text{ en}}\) and \(\bm X^{\text{ ser}}\). 
The first subproblem for energy management and edge server decisions is formulated as
\begin{align*}
	\mathcal{P}_{1\text{-A}}:
	\min_{\bm X^{\text{ en}},\bm X^{\text{ ser}}} \quad
	& \sum_{t \in \mathcal{T}} G_t^{\text{ price}} p_t^{\text{ grid}} \Delta t, 
	\quad
	\text{s.t. }(1)-(13).
\end{align*}

The numbers of variables and constraints in $\mathcal{P}_{1\text{-A}}$ scale as $\mathcal{O}(IT)$, where $I=|\mathcal{I}|$ and $T=|\mathcal{T}|$ denote the numbers of EVs and time slots, respectively, while the number of integer server activation variables scales as $\mathcal{O}(T)$.
Gurobi can be used to solve this MILP using its branch-and-cut framework, yielding $\bm{X}^{\text{en}(n)}$ and $\bm{X}^{\text{ser}(n)}$.


\subsubsection*{Subproblem 2: Workload Scheduling}
Given $\bm{X}^{\text{ser}(n)}$, subproblem $\mathcal{P}_{1\text{-B}}$ optimizes $\bm X^{\text{ en}}$ and $\bm{X}^{\text{tr}}$ as

\begin{align*}
	\mathcal{P}_{1\text{-B}}:
	\min_{\bm X^{\text{ en}},\bm X^{\text{ tr}}} \quad
	& \sum_{t \in \mathcal{T}} G_t^{\text{ price}} p_t^{\text{ grid}} \Delta t, 
	\quad
	\text{s.t. }(1)-(13).
\end{align*}
Due to the remaining bilinear terms involving $k_{i,t}$ and $a_{i,t}$, $\mathcal{P}_{1\text{-B}}$ remains a nonconvex MIQCP.
It contains $\mathcal{O}(IT)$ integer training variables and $\mathcal{O}(IT)$ bilinear terms. Gurobi solves the nonconvex MIQCP using spatial branch-and-bound with convex relaxations. 
Although the subproblem size grows approximately linearly with $IT$, the branch-and-bound search has exponential worst-case complexity. 
Therefore, $\mathcal{P}_{1\text{-B}}$ generally dominates the computational burden as the number of EVs increases.
For $R$ AO iterations, the overall computational cost is $\mathcal{O}\!\left(\mathcal{C}_{\text{ init}} +R(\mathcal{C}_{A}+\mathcal{C}_{B})\right)$, where $\mathcal{C}_{\text{ init}}$, $\mathcal{C}_{A}$, and $\mathcal{C}_{B}$ denote the solution costs of initialization, $\mathcal{P}_{1\text{-A}}$, and $\mathcal{P}_{1\text{-B}}$, respectively.

\begin{table}[t] 
	\centering
	\caption{Parameter Setting}
	\label{tab:parameters}
	\setlength{\tabcolsep}{12pt}
	\begin{tabular}{@{}l l | l l@{}}
		\hline
		\multicolumn{4}{c}{Parameters of energy} \\
		\hline
		$E_i^\text{min}$ (kWh) & $1$ 
		& $E_i^\text{max}$ (kWh) & $100$ \\
		$E_{i,0}$ (kWh) & $[10,50]$ 
		& $E_i^\text{req}$ (kWh) & $[80,90]$ \\
		$\eta_i^\text{c},\eta_i^\text{d}$ & $0.96$ 
		& $P_i^\text{c,max}$ (kW) & $40$ \\
		$P_i^\text{d,max}$ (kW) & $5$ 
		& $P_i^\text{ind}$ (kW) & $0.2$ \\
		$\delta_i$ & $[0.02,0.03]$ 
		& $P^{\text{s,max}}$ (kW) & $20$ \\
		$P_i^\text{tx}$ (W) & $[1,2]$ 
		& $\rho$ & $0.3$ \\
		\hline
		\multicolumn{4}{c}{Parameters of computing} \\
		\hline
		$L$ & $32$ 
		& $B$ & $256$ \\
		$H$ & $4096$ 
		& $S$ & $1024$ \\
		$V$ & $51200$ 
		& $Q$ & $4$ \\
		$B_i^\text{s}$ (MHz) & $20$ 
		& $\sigma^2$ (dBm/Hz) & $-134$ \\
		$G_i^\text{s}$ & $[10^{-9},10^{-7}]$ 
		& $F^{\text{s,max}}$ (GHz) & $15$ \\
		  $F^{\text{max}}_i$(GHz) & $[1,3]$
		& $D^\text{s}$ & $1800$ \\
		$C^\text{s}$ & $32$ 
		&$K^\text{req}_i$ & $[50,70]$
		 \\
		\hline
		\multicolumn{4}{@{}l}{\scriptsize $[a,b]$ denotes a uniform distribution over the range.} \\
	\end{tabular}
\end{table}

\section{Simulation Results}
\subsection{Simulation Setup}
Consider a 6.7B LLM for each EV in a CCS equipped with $N=9$ edge servears and serving up to 300 EVs over $T=24$ time slots with $\Delta t=1$ h.
The EV arrival and departure behaviors are synthesized from the open source ACN-Data \cite{acndata_2019}. 
To emulate heterogeneous onboard computing capability, the EVs are divided into three computational tiers: low end EVs with probability $30\%$ and $\{F_i^\text{max}\in[1.0,1.4]\text{ GHz}, C_i=4, D_i=8192\}$, mid range EVs with probability $50\%$ and $\{F_i^\text{max}\in[1.3,2.0]\text{ GHz}, C_i=8, D_i=9216\}$, and high end EVs with probability $20\%$ and $\{F_i^\text{max}\in[2.0,3.0]\text{ GHz}, C_i=64, D_i=2048\}$.   
The TOU electricity price is obtained from \cite{TOU}.
Based on \cite{liuchang2026,EVparameter}, the parameters of the system are summarized in Table~\ref{tab:parameters}.
The mixed-integer subproblems are solved by Gurobi using its default relative MIP optimality gap of 0.01\%.
For the outer AO procedure, the convergence tolerance is set to $\epsilon=10^{-4}$.

\subsection{Algorithmic Performance}

To evaluate Algorithm 1, we vary the number of EVs from 10 to 300.
As shown in Table~\ref{tab:scalability}, both initialization and AO times increase with problem size, while AO converges within four iterations.
For comparison, $\mathcal{P}_1$ is directly solved using Gurobi with a 5.24\% MIP gap and a 24~h time limit.
Gurobi obtains feasible solutions only for the 10- and 50-EV cases, requiring 1163.10~s and 85338~s (23.7 h), respectively, and exceeds the 24~h limit for larger cases.
In contrast, the proposed AO algorithm obtains solutions with practical runtimes by decomposing $\mathcal{P}_1$ into tractable subproblems.
Larger-scale systems can be partitioned into smaller subsystems, each optimized using the proposed algorithm to balance runtime and system cost.

\begin{table}[t]

	\centering
	\caption{Performance of the Proposed AO Algorithm}
	\label{tab:scalability}
	\setlength{\tabcolsep}{4pt}
	\begin{tabular}{cccccc}
		\hline
		& \multicolumn{3}{c}{Algorithm 1}
		& \multicolumn{2}{c}{Gurobi ($\mathcal{P}_1$, 5.24\% gap)} \\
		\cline{2-4}\cline{5-6}
		\# EVs & Initialization (s) & AO (s) & Cost (\$) & Runtime (s) & Cost (\$) \\
		\hline
		10  & 3.69   & 1.08  & 263.84 & 1163.10 & 264.90 \\
		50  & 10.94   & 1.14  & 1149.63 & 85338.00 & 1170.15 \\
		100 & 22.88   & 1.84  & 2264.29 & $>24$ h & -- \\
		200 & 125.46  & 25.64 & 4518.03 & $>24$ h & -- \\
		300 & 1003.97 & 58.51 & 6837.12 & $>24$ h & -- \\
		\hline
	\end{tabular}

\end{table}


\begin{table}[t]
	\centering
	\caption{Cost Comparison Among Different Models}
	\label{tab:cost_comparison}
	\setlength{\tabcolsep}{5pt}
	\renewcommand{\arraystretch}{1.1}
	\begin{tabular}{@{}c c c c c@{}}
		\hline
		\multirow{2}{*}{Model}
		& \multicolumn{3}{c}{Energy (kWh)}
		& \multirow{2}{*}{Total Cost (\$)} \\
		\cline{2-4}
		& EV Discharging & EV Charging & Servers & \\
		\hline
		Proposed
		& 592.24
		& 6249.44
		& 204.16
		& 2264.29 \\
		Model 1
		& 0
		& 5606.81
		& 210.18
		& 2376.52 \\
		Model 2
		& 807.03
		& 6439.03
		& 528.38
		& 2390.15 \\
		\hline
	\end{tabular}
\end{table}

\subsection{Model Comparison}
To evaluate the performance of the proposed model, two ablated models are established for comparison:
\begin{itemize}
	\item \emph{Model 1 (No EV Discharging):} EVs can only be charged, while discharging is disabled by enforcing $p_{i,t}^{\text{d}}=0, \forall i\in\mathcal I, t\in\mathcal T$.
	\item \emph{Model 2 (Min EV Computing):} The local computing resource utilization of EVs is minimized by fixing $a_{i,t} = 1, \forall i \in \mathcal{I}, t \in \mathcal{T}$, and all remaining $(L-1)$ transformer layers are offloaded to the edge servers.
\end{itemize}
The following results are obtained for 100 EVs.
In Table~\ref{tab:cost_comparison}, the proposed model achieves the lowest total energy cost, reducing it by \$112.23 and \$125.86 compared with Model 1 and Model 2, respectively. 
Model 1 disables EV discharging and cannot exploit price variations through coordinated charging and discharging, resulting in less cost reduction despite lower EV charging energy.
Model 2 offloads most workloads to edge servers, increasing server energy consumption.

\subsection{Energy and Workload Scheduling Results}
\begin{figure}[t]
	\centering
	\includegraphics[width=\linewidth]{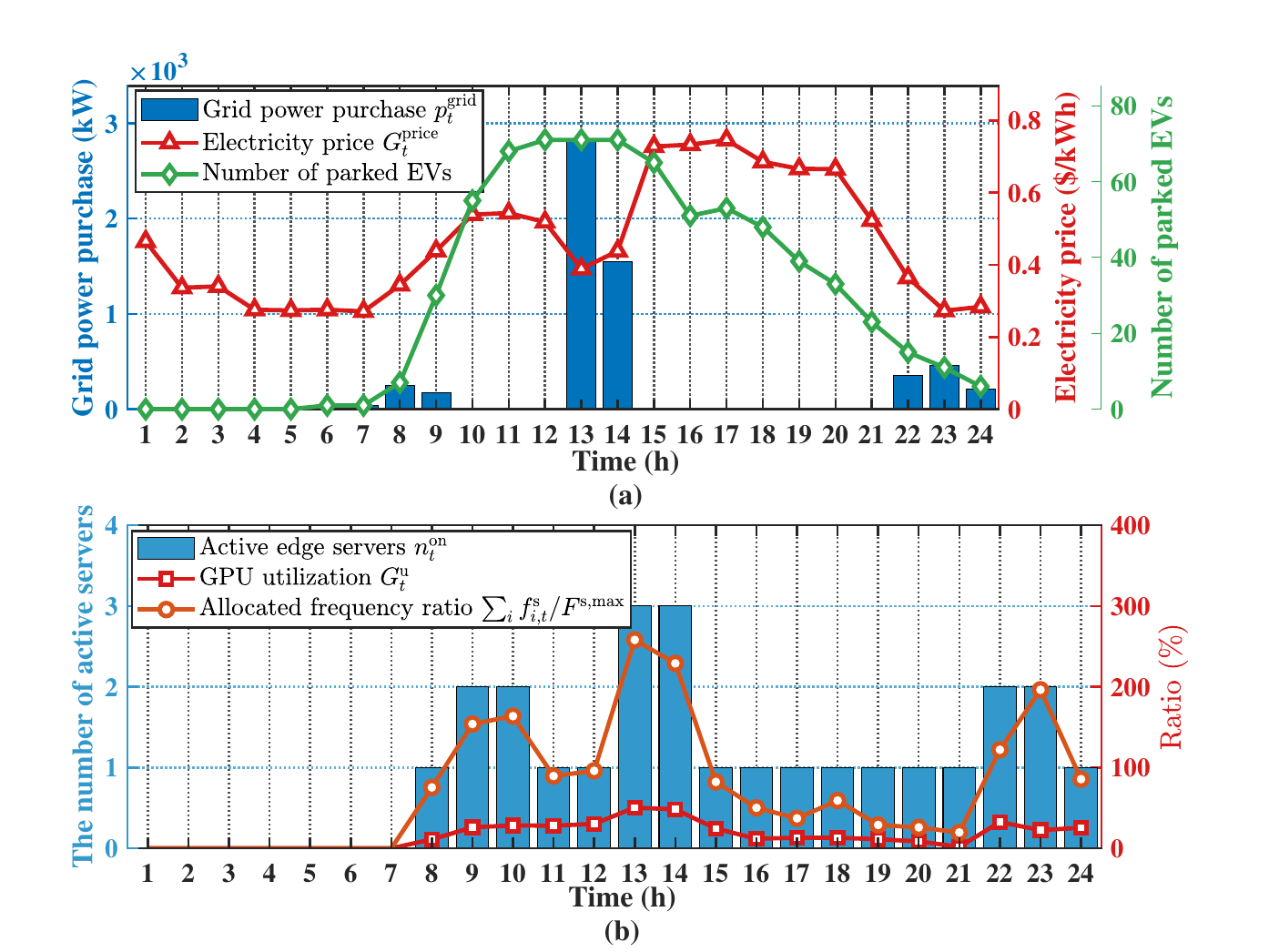}
	\caption{(a) Grid power purchased by the CCS and (b) edge server operation results of  the proposed model.}
	\label{fig:energy_scheduling}
\end{figure}

Fig.~\ref{fig:energy_scheduling} illustrates the optimized energy and edge server resource decisions over the 24-hour horizon.
As shown in Fig.~\ref{fig:energy_scheduling}(a), grid power purchase is shifted toward low price periods and reduced during high price periods, indicating that the model leverages EV energy storage to shift energy demand from high price to low price periods.
Fig.~\ref{fig:energy_scheduling}(b) shows that the number of active edge servers, GPU utilization, and allocated frequency ratio are adjusted according to training demand and parked EV availability.
In this simulation, low price periods overlap with high parked EV availability, causing both energy consumption and computing workload to be concentrated in these time slots (e.g., 13:00--14:00).
When electricity prices are low and sufficient EVs are parked (e.g., 13:00--14:00), more edge servers are activated to support LLM fine-tuning; during high price periods (e.g., 15:00--20:00), both grid power purchase and edge server usage are reduced.

\begin{figure}[t]
	\centering
	\includegraphics[width=\columnwidth]{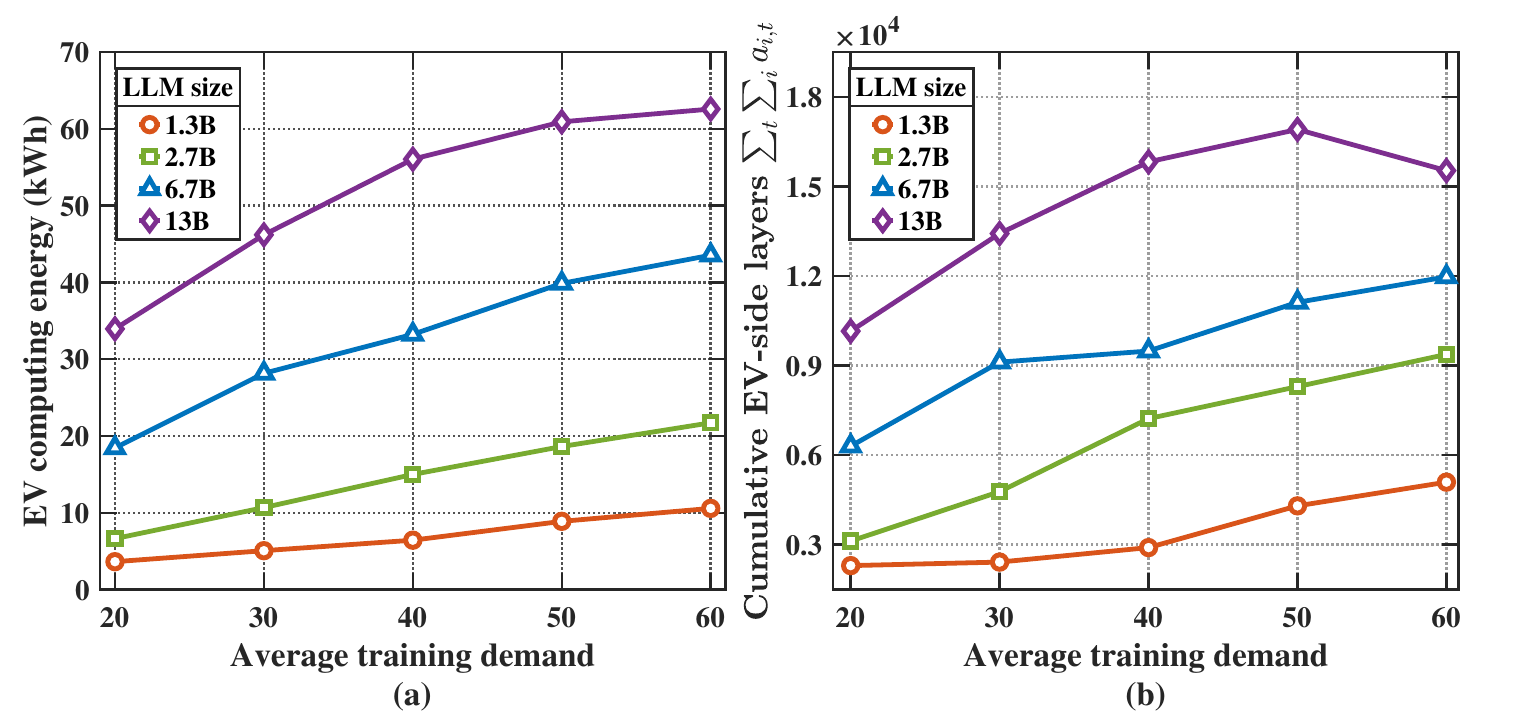}
	\vspace{-1mm}
	\caption{(a) EV computing energy and (b) cumulative EV-side layers under different average training demand and LLM sizes in the proposed model.}
	\label{fig:sensitivity}
\end{figure}

We evaluate the sensitivity of the proposed model to LLM size and average training demand, $\sum_{i\in\mathcal{I}}K_i^{\text{req}}/|\mathcal{I}|$.
Fig.~\ref{fig:sensitivity} shows that EV computing energy generally increases with both factors, while cumulative EV-side layers, $\sum_{t\in\mathcal{T}}\sum_{i\in\mathcal{I}}a_{i,t}$, generally increase with training demand as more training slots are activated.
For the 13B LLM, however, the cumulative EV-side layers decrease when the average training demand increases from 50 to 60. 
Here, the parking constraint $x_{i,t}\leq B_{i,t}$ limits further training-slot activation for some EVs.
The model therefore offloads more layers to faster edge servers, shortening EV computation time per step and allowing larger $k_{i,t}$ to meet $K_i^{\text{req}}$ within the available slots.
The lower EV computing energy per step partially offsets the energy increase caused by additional steps, so total EV computing energy still rises, but with a smaller increment.

\section{Conclusion}

This letter investigates the energy cost minimization of EV-edge collaborative LLM fine-tuning in a CCS. 
The model jointly optimizes EV energy management, workload partitioning, and edge resource allocation, and an AO algorithm is developed to efficiently solve the resulting MINLP problem.
Simulation results show that the proposed algorithm achieves practical computational efficiency, and the proposed model reduces total energy cost compared with the two ablated models.
This letter provides an effective solution for integrating EV energy flexibility and computing resources in edge-assisted LLM services.

\bibliographystyle{IEEEtran}
\bibliography{LLM2}

\end{document}